%% file: main.tex
\documentclass[twocolumn]{IEEEtran}
\IEEEoverridecommandlockouts
\usepackage{caption}
\usepackage[nolist]{acronym}
\usepackage{cite}
\usepackage{amsmath,amssymb,amsfonts}
\usepackage{algorithmic}
\usepackage[ruled, linesnumbered, vlined]{algorithm2e}
\usepackage{graphicx}
\usepackage{xcolor}
\usepackage{textcomp}
\usepackage{subfigure}
\usepackage{subcaption}
\usepackage{array}
\usepackage{setspace}
\usepackage{hyperref}
\usepackage{ulem}
\usepackage{booktabs}
\usepackage{comment}

\newcolumntype{C}[1]{>{\centering\let\newline\\\arraybackslash\hspace{0pt}}m{#1}}

\usepackage{array}
\newcolumntype{P}[1]{>{\centering\arraybackslash}p{#1}}

\begin{document}
\bstctlcite{IEEEexample:BSTcontrol}

\SetKwInput{KwInput}{Input}                % Set the algorithm Input
\SetKwInput{KwOutput}{Output}               % set the algorithm Output

\title{Post-Disaster Restoration for Elastic Optical Networks with Multi-Path Approach Using Maximum Flow Algorithm}

\author
{
\IEEEauthorblockN{
Eonassis O. Santos\IEEEauthorrefmark{1},
Augusto O. Perin\IEEEauthorrefmark{1}
Juliana de Santi\IEEEauthorrefmark{2}, 
Gustavo B. Figueiredo\IEEEauthorrefmark{1}
} \\

\IEEEauthorblockA{\IEEEauthorrefmark{1} Federal University of Bahia, Bahia, Brazil. Email: \{eonassissantos, augustoperin, gustavobf\}@ufba.br}\\
\IEEEauthorblockA{\IEEEauthorrefmark{2}Federal University of Technology - Paran\'{a}, Brazil. Email: jsanti@utfpr.edu.br} \\

}

\maketitle

\thispagestyle{empty}

\begin{abstract}
Natural disasters, like earthquakes and hurricanes, pose significant threats to optical backbone networks, requiring robust post-disaster recovery models. This article proposes a restoration model for Elastic Optical Networks (EON) utilizing a Temporal Variant Graph (TVG) and the maximum flow algorithm. The model focuses on preserving connectivity, bandwidth, and reliability, addressing severed or unreliable connections after a disaster. Resource-constrained post-disaster networks manage with QoS-based relaxation policies, optimizing resource utilization. Simulations compare the proposed model with existing algorithms, demonstrating its effectiveness in balancing resource utilization and service reliability in critical post-disaster network recovery.

\end{abstract}

\begin{IEEEkeywords}
Natural Disasters, Recovery Model, Elastic Optical Networks, Maximum Flow Algorithm.
\end{IEEEkeywords}

\acresetall

\section{Introduction}~\label{sec:Introduction}

Communication networks play a vital role in delivering essential services like remote work, electronic banking, e-government, and smart network management. Reliability is crucial for uninterrupted access to these services. Optical networks, known for high capacity and long-distance transmission, serve as the backbone. They face threats, including catastrophic events causing simultaneous failures in multiple components \cite{Rak:2021}.

Natural disasters (e.g., floods, fires, earthquakes) and human activities (e.g., EMP attacks, DDoS attacks) pose significant risks to optical networks. With the rise in such events, disaster resilience becomes critical. Resilience mechanisms are necessary as standard protection is insufficient for large-scale disasters \cite{Jacek2020}. Disaster resilience defines a network's ability to maintain service amid disasters \cite{Jacek2020}.

The impacts of disasters range from network link failures to resource shortages, disrupting services and revenue \cite{Zou:22}. Resilience mechanisms are essential in all disaster phases:

\begin{enumerate}
\item[i.] Before a disaster, use proactive mechanisms, such as pre-allocating alternative transmission paths in case of failure (redundancy);
\item[ii.] In the (usually short) period between receiving a disaster alert and the actual impact of the disaster, for example, evacuate critical data and services immediately before the disaster impact;
\item[iii.] After a disaster, use reactive post-disaster recovery techniques that can maximize network utility after the disaster, such as installing temporary wireless links to replace affected wired links.
\end{enumerate}

\begin{figure}[tbp]
\center
\includegraphics[scale = 0.4]{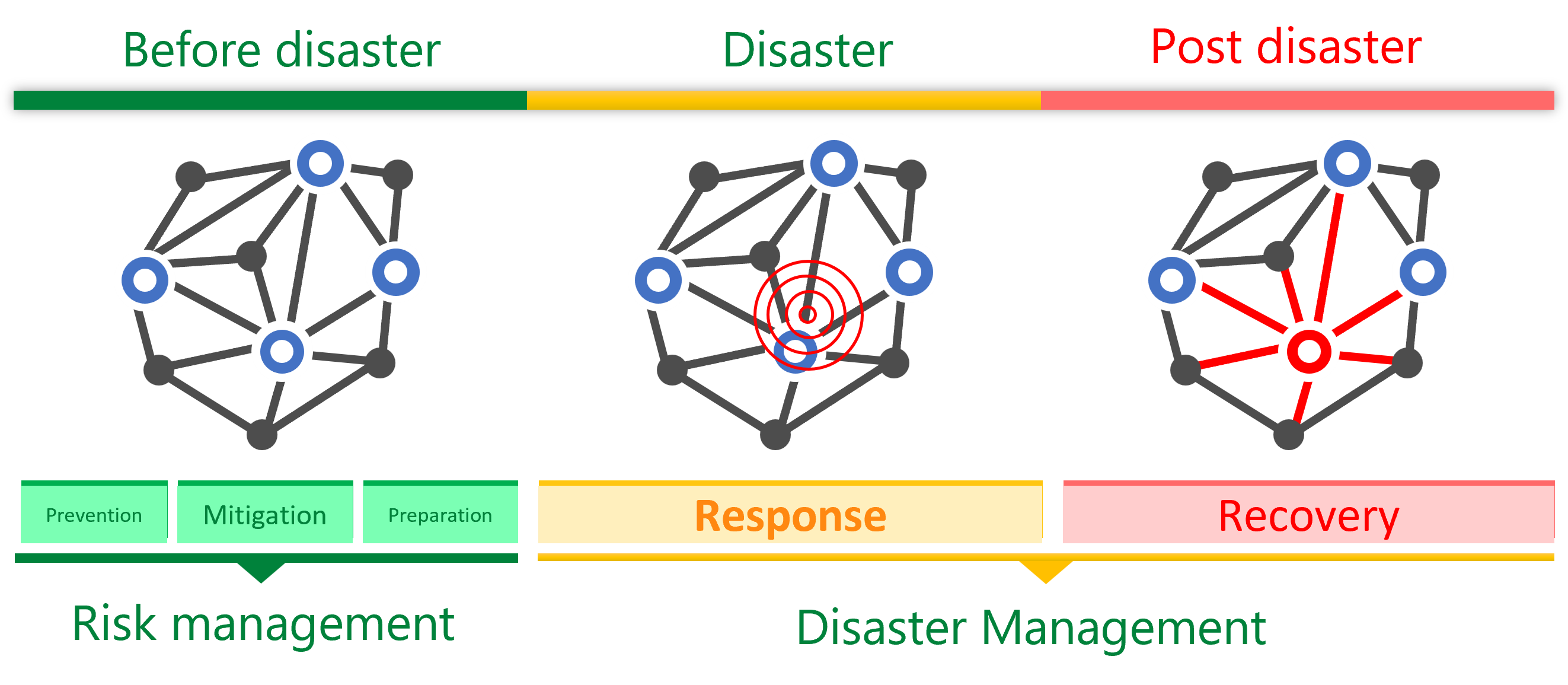}
\caption{Network operation steps in disaster scenarios.}
\label{fig:etapas}
\end{figure}

Figure~\ref{fig:etapas} illustrates a disaster scenario with the described three stages and measures that can be taken in each stage: before the disaster, preventive, mitigation, and disaster operation risk management measures can be adopted; when the disaster starts, disaster management involves two instances, immediately after it occurs, which is the disaster response, and after the disaster with network recovery efforts.

To try to address or mitigate the effects of network failures, over the past decades, several articles have proposed restoration techniques \cite{Rak:2021} e \cite{Ju:2022}. This article is focused on a post-disaster scenario, attempting to restore services affected by a disaster or a sequence of them. In this method, we reconfigure the interrupted services using the available capacity in the network. This leads to the consumption of fewer resources since no pre-allocated redundancy is provisioned for any link. As the network capacity is limited, the method does not guarantee the restoration of all services affected by the failures.

When the network experiences outages due to one or more disasters, network resources are depleted, and we cannot reallocate all affected requests. In this article, a Maximum Flow Restoration Algorithm (MFRA) is proposed. After the requests' failure, it attempts to restore them by allocating them through another path, and if unsuccessful, it splits the request into multiple paths using the Maximum Flow algorithm in an attempt to meet the demand. This behavior is further explained in Section ~\ref{sec:maxf} of the paper.

\subsection{Related Works} ~\label{sec:works}
Over the past decades, several studies have developed strategies to restore networks after failures in nodes or links. In this section, we will address relevant approaches that relate to our work.

In \cite{Moghaddam:18}, researchers categorized connection requests into Immediate Reservation (IR) or Advance Reservation (AR) and proposed an Integer Linear Programming (ILP) formulation for Elastic Optical Networks (EONs) with static and multi-class traffic. The complexity led to heuristic solutions. \cite{Shakouri:21} suggested a Proactive Restoration Mechanism with Low Re-provisioning (PR-LR), reducing backup paths during re-provisioning based on completion times. \cite{KUMAR:2020} addressed simultaneous failure in two links with immediate node action, while \cite{Anwar:18} proposed an adaptive spectrum allocation algorithm using relative cost and machine learning.

\cite{Ferdousi:20} proposed a progressive joint network and data center recovery using Integer Linear Programming (ILP) and a Joint Progressive Network and Data Center Recovery (JPR) algorithm. \cite{Zhao:19} introduced a Multi-failure Restoration Algorithm based on Reinforcement Learning (RL-MRA), and \cite{Regis:18} proposed Differentiated Restoration based on Multipath (DiffRM) for disaster recovery, considering bandwidth and restoration delay.

The study \cite{alex23} introduces a Dynamic Multicriteria Restoration Algorithm (MCRA), combining the Analytic Hierarchy Process (AHP) and Gray Relational Analysis (GRA), providing a contextual and practical solution for network operators.

The article \cite{juliana23} employs Integer Linear Programming (ILP) to minimize recovery time, reduce the number of reallocations, and reduce wavelength usage. The proposed strategy is innovative in integrating service reallocation with awareness of the risk of cascade failures, aiming to restore services to reduce the risk of new disruptions caused by the same failures that initially affected them.

%==========================================
\section{Dynamic graphs and flows in EON networks}~\label{sec:multi}
 
The escalating interest in dynamic graph research, particularly in Elastic Optical Networks (EONs), is notable \cite{casteigts2012timevarying}. This section delves into the evolution of this field, spotlighting time-varying graphs (TVGs) and their role in post-disaster restoration in EONs, especially concerning cascade failures.

We'll revisit early milestones in dynamic graph research, covering fundamental concepts highlighted in pioneering studies \cite{Holme_2015}. Then, we'll focus on flows in EONs, exploring the practical relevance of these graphs in capturing the temporal evolution of relationships among network components.

The subsequent section introduces dynamic algorithms for maximum flow and minimum cost, forming a vital theoretical foundation for later proposed strategies \cite{ford2010flows}. Notably, the discussion will delve into the maximum flow algorithm, crucial in graph theory, emphasizing its applicability in diverse scenarios like transportation and communication networks \cite{Ford1956}.

The discourse progresses to the complexity of the minimum cost flow problem over time, examining challenges and strategies related to dynamic contexts. Existing algorithms, while effective, often lack practical experimentation, leading to a gap between theory and empirical validation \cite{VERNET2021203}.

To address cascade failure events in EONs specifically, we present the Maximum Flow-based Restoration Algorithm (MFRA), aiming to optimize the restoration of connections disrupted by disasters, utilizing the concept of maximum flow in an auxiliary graph.

\subsection{Time-varying graph (TVG)} \label{sec:tvg}

Research on dynamic graphs has been prominent recently. In this section, we'll delve into early work on dynamic graphs, focusing on specific studies related to flow problems in the context of post-disaster restoration in EON networks with cascade failures.

\cite{Holme_2015} introduces ``temporal networks", modeling communication, transportation, and biological networks using this approach. The work explores ways to represent and analyze temporal networks, discussing their structures.

\cite{casteigts2012timevarying} proposes ``time-varying graphs" (TVG) and outlines key concepts like trajectories. They present three perspectives on dynamic graph evolution, focusing on edges, vertices, and the graph itself, and classify TVGs based on structure and properties.

A ``Time-Varying Graph" (TVG) dynamically models relationships between network components. In computer networks, connections can change, especially in cascade disaster scenarios, leading to network failures \cite{Holme_2015}.

\cite{DBLP:journals/corr/Michail15} uses ``temporal graphs" in their work, presenting structural properties and research on graph problems in dynamic contexts.

While works considered time as discrete, it is possible to consider it as continuous \cite{ANDERSON:1982:10.1287/moor.7.4.501}. Discretization is often necessary for solving optimization problems.

Various optimization problems have been explored in dynamic graphs, from the shortest path \cite{XUAN2003} to the minimum spanning tree \cite{Huang10.1145/2723372.2723717} and the traveling salesman problem \cite{MICHAIL20161}. Flows have also been extensively studied in this context due to their practical relevance.

A TVG captures temporal fluctuations in network connectivity, providing a realistic representation of the dynamic environment in which computer networks operate. This is crucial for analyzing and optimizing network performance, diagnosing problems, predicting failures, and planning improvements in constantly changing conditions \cite{VERNET2021203}.

Dynamic graphs extend traditional graphs with dynamism in sets of vertices and/or arcs, modifying over time. Vertices and arcs can appear or disappear, and the weights on them may depend on time.

\subsection{Maximum Flow and Minimum Cost Dynamic Algorithms} \label{sec:maxf}

The maximum flow algorithm, a fundamental graph theory technique, determines the maximum flow through a network, respecting edge capacities. Widely applied in transportation, communication, and logistics networks \cite{ford2010flows}, it optimizes routes from a source to a destination while assigning and respecting edge capacities \cite{VERNET2021203}.

Research on dynamic graph flows traces back to Ford and Fulkerson in the 1950s \cite{Ford1956,Ford1958}, initially adding temporal dimensions to graphs with constant parameters over time.

The well-known Ford-Fulkerson algorithm utilizes augmenting paths to iteratively increase flow until further augmentation is impossible \cite{Ford1956,Ford1958}.

The NP-hard minimum-cost flow over time problem maintains complexity with changing parameters. In scenarios with varying parameters at each time step, the data size becomes linear in \(T\). Solving this with a polynomial algorithm in \(T\) results in a polynomial solution, although most studies present pseudo-polynomial or approximation algorithms.

Many theoretical studies explore minimum-cost flow problems in dynamic contexts, lacking computational experiments for validation. Notably, the problem of expected maximum temporal flow stands out, randomly choosing presence labels for a fixed subset of graph edges.

Additional research explores models with time-varying parameters, presenting an SSP-based algorithm for the minimum-cost flow problem \cite{cai}. Another proposes an algorithm for the maximum flow of minimum cost in graphs with time-dependent capacities and travel times \cite{parpalea}.

\begin{figure}[bp]
\center
\includegraphics[scale = 0.18]{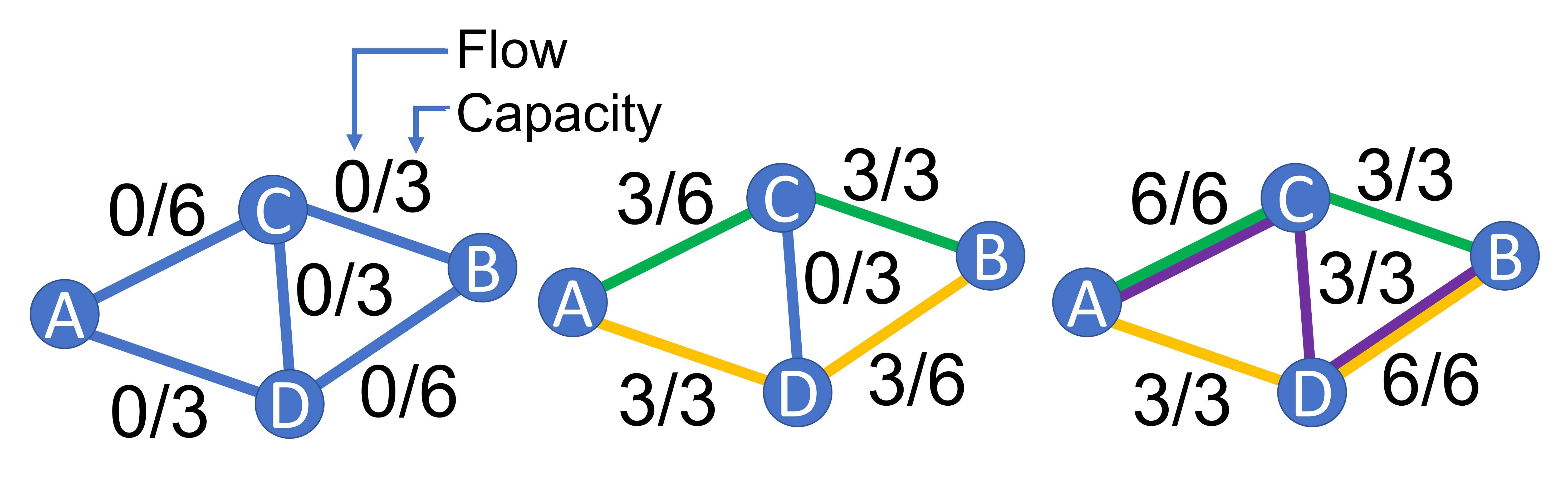}
\caption{How the maximum flow algorithm works.}
\label{fig:maxflow}
\end{figure}

In Figure \ref{fig:maxflow}, we illustrate a network scenario applying the maximum flow algorithm. Assuming unlimited capacity at the source (A) and the destination (B) as the sink, the algorithm allocates starting with edge A-C. The subsequent hop, C-B, being the closest to B, has a capacity of 3, occupying 3 slots in the path A-C-B. The other exit from A, edge A-D, has 3 available slots. The path D-B in D, closest to B with 6 slots, is limited by the 3 slots in the A-D path, resulting in a 3-slot capacity. The path A-C-D-B has the final three free slots. With this last occupation, no more slots between A and B are available, yielding the maximum flow of 9 in this configuration.

\subsection{Maximum Flow Restoration Algorithm} \label{sec:MFRA}

\begin{figure}[htbp]
\center
\includegraphics[scale = 0.4]{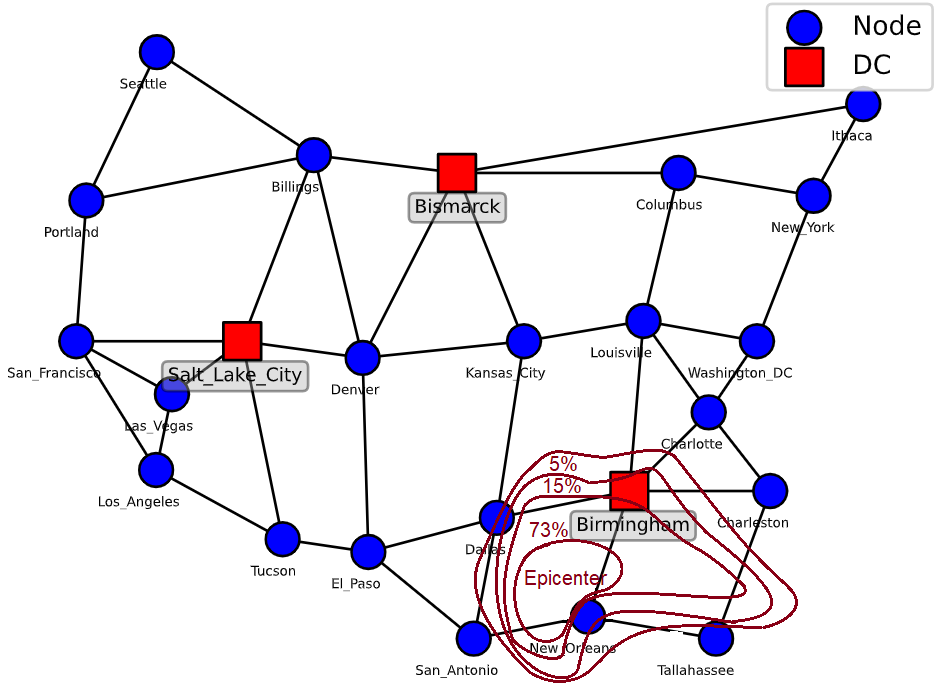}
\caption{Example of a disaster with potential cascading failures in the USA Topology.}
\label{fig:top_faulie}
\end{figure}

Cascade failure events occur when network elements near the epicenter of a disaster are impacted. A visual example is presented in Figure \ref{fig:top_faulie}, representing the epicenter of a disaster with the potential for propagation, affecting the surrounding regions. The probability of an element being affected is determined by its proximity, both physically and in terms of interdependence, as illustrated by the percentages mentioned in Figure \ref{fig:top_faulie} (for example, 73\%, 15\%, and 5\%) \cite{juliana23}.

In a context where requests have independent arrivals and departures, the network's effectiveness is governed by provisioning and restoration strategies. Each connection request (\(C\)), composed of \(C = (S, D, HT, BW)\), details the source node (\(S\)), holding time (\(HT\)), and requested bandwidth (\(BW\)).

This article proposes the Maximum Flow Restoration Algorithm (MFRA) strategy, which restores connections affected by an initial disaster or cascade failure using the maximum flow algorithm. The MFRA strategy is formally described in Algorithm \ref{MRFA}, utilizing a time-varying graph (\(TVG\)) to represent the post-disaster network. It is executed whenever a connection \(C\) of provisioned services is interrupted due to a disaster.

When a network failure occurs, Algorithm \ref{MRFA} is triggered with input \(C = (S, D, HT, BW)\) and the altered \(TVG\) graph at that moment (line~\ref{line:input}). The algorithm initializes vector paths, TMP\_paths, SlotsPathsMF, and the variable BWPathsMF (lines~\ref{line:elsenull}-\ref{line:BWPathsMF}). The maxflow function calculates the maximum flow between source (\(S\)) and destination (\(D\)), returning paths and their maximum flow, sorted by hops (line~\ref{line:maxflow}). Variable \(TMP\_BW\) stores the interrupted request's bandwidth (line~\ref{line:tpmbw}). A loop iterates through paths to reallocate the request (line~\ref{line:formain}). The SlotsBP function identifies available slots and bandwidth for each path (line~\ref{line:SlotsBWPath}). \(TMP\_BW\) is subtracted from the bandwidth passed on the path (line~\ref{line:BWPathminus}). The path and free slots are added to \(TMP\_paths[]\) (line~\ref{line:SlotsPathplus}). The algorithm checks if \(TMP\_BW\) is zero or less, indicating request fulfillment (line~\ref{line:iftpmbw}). If true, \(paths\) receives \(TMP\_paths\), and the loop breaks (lines~\ref{line:retpaths}-\ref{line:Break}).

The slot allocation algorithm checks the returned vector for paths and slots. If empty, it blocks the request; if not, it allocates using the First-In, First-Out (FIFO) algorithm in a greedy manner.

\begin{algorithm}[ht]
\caption{Maximum Flow Restoration Algorithm (MRFA)}
\label{MRFA}
\DontPrintSemicolon
\KwInput{$TVG[ ], S, D, HT, BW$} \label{line:input}
\KwOutput{$paths[ ]$} \label{line:paths}
$paths \gets[]$\;\label{line:elsenull}
$TMP\_ paths[ ]  \gets []$\;\label{line:tpmpatch}
$SlotsPathsMF \gets []$\;\label{line:SlotsPathsMF}
$BWPathsMF \gets 0$\;\label{line:BWPathsMF}
$pathsMF[ ] \gets maxflow(TVG[ ], S, D )$\; \label{line:maxflow}
$TMP\_BW \gets BW$\; \label{line:tpmbw}
\For{$i = 0$  to  $length(pathsMF[])$} { \label{line:formain}
    $SlotsPath, BWPath \gets SlotsBP(pathsMF[i])$\; \label{line:SlotsBWPath}
    $TMP\_BW $-=$ BWPath$\;\label{line:BWPathminus}
    $TMP\_ paths[ ] $+=$ [pathsMF[i], SlotsPath$]\;\label{line:SlotsPathplus}
    \If{TMP\_BW \textless= 0}{\label{line:iftpmbw}
        $paths \gets TMP\_ paths[ ]$\;\label{line:retpaths}
        $Break$\;\label{line:Break}
    }        
} 

\end{algorithm}

\subsection{Complexity analysis} \label{sec:complex}
 
The complexity of the proposed MFRA \(\ref{MRFA}\) is calculated as follows: Finding the K shortest paths between the O-D pairs is performed in $O(V^2)$ \(Dijkstra's algorithm\), where $V$ is the number of vertices. Searching for each lightpath to be restored can be done in $O(N)$, where $N$ is the number of affected lightpaths. The maximum flow algorithm has a complexity of $O(E \cdot f^*)$, where $E$ is the number of edges in the network and $f^*$ is the value of the maximum flow. Spectrum allocation is done using the First-Fit policy, which has a complexity of $O(YZ)$, where $Y$ is the number of slots and $Z$ is the length of the path. Thus, the resulting asymptotic complexity of the proposed algorithm is $O(V^2+N+E\cdot f^*+YZ)$.

%==========================================
\section{Performance evaluation}~\label{sec:desenpenho}

The proposed algorithm was implemented using the Simpy library for evaluation. The experiment utilized a machine with a 64-bit Intel Core i5-7500T processor, 4 cores, 8 MB cache, 2.7 GHz frequency, and 16 GB RAM, running Python 3.

Simulations assessed the MRFA strategy, employing the nearest available path for initial service provisioning. For comparison, the Path Restoration Algorithm with Probability Awareness (PRPA) \cite{juliana23} was used, considering cascade failures. PRPA aims to minimize new interruptions by integrating service reallocation with cascade failure risk awareness.

The simulation used the USA topology (24 nodes, 43 links, 80 wavelengths each way) \ref{fig:top_faulie}. Ten simulation runs were performed for each curve point, with 100,000 service requests following a Poisson distribution. Light channels had a 12.5 GHz bandwidth, and request bandwidth ranged exponentially from 100 to 400 GB/s. Figure \ref{fig:top_faulie} depicts one of ten disaster zones, with an epicenter, cascades, and associated probabilities. Each zone was replicated once. The time between epicenter disasters follows a uniform distribution, and consecutive cascade intervals are 3,600 time units. Simulated connections have an exponentially distributed holding time (average of 8.64 time units), and disaster duration is exponentially distributed (average of 4.32 time units). Request origins are uniformly distributed among all network nodes. For cascades, three events are considered with probabilities of 73\%, 15\%, and 5\%, as defined by Colman and Meixner \cite{ColmanMeixner2015}.

\subsection{Results}\label{sec:resultob}

\begin{figure}[htbp]
\center
\includegraphics[scale = 0.47]{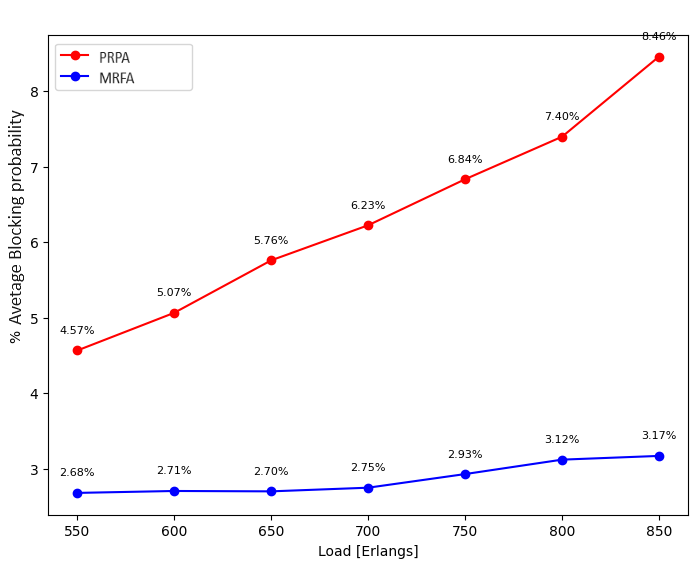}
\caption{Blocking probability.}
\label{fig:bloqueio}
\end{figure}

This is done to assess the impact of the number of hops and the probability of cascade failure on restoration decisions. Figure \ref{fig:bloqueio} demonstrates that the blocking rate presented by the proposed MFRA algorithm in this article is lower than the comparison algorithm PRPA. Comparing them, we conclude that MFRA is more efficient for this scenario, being, on average, 4\% more efficient than PRPA.

\begin{figure}[htbp]
\center
\includegraphics[scale = 0.46]{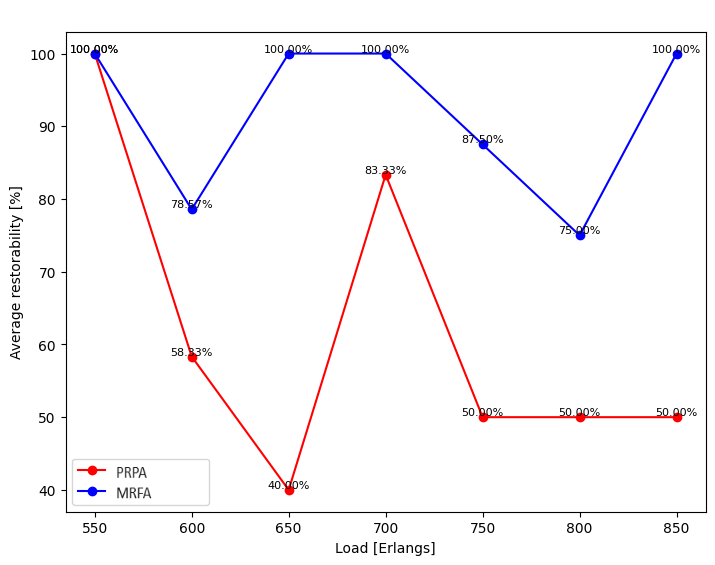}
\caption{Restorability rate.}
\label{fig:testorabi}
\end{figure}

Despite the lower number of re-interruptions achieved by MFRA contributing to higher availability (i.e., the ratio between the sum of service uptime and the sum of their hold times), the proposed PRPA algorithm has a higher restorability rate in four cases, reaching 100\% of restored links, as illustrated in Figure \ref{fig:testorabi}.

\begin{figure}[htbp]
\center
\includegraphics[scale = 0.46]{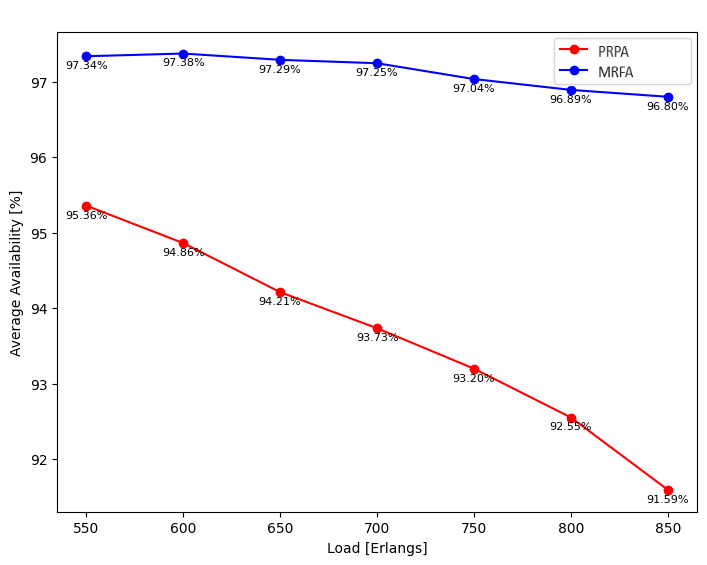}
\caption{Availability rate.}
\label{fig:availability}
\end{figure}

Figure \ref{fig:availability} shows that the restorability achieved by MFRA is higher than that achieved by PRPA. This is explained by the fact that the number of interruptions in MFRA is lower, leading to fewer opportunities to restore services.

%==========================================
\section{Conclusion} \label{sec:conclusion}

This article introduces the Maximum Flow-based Restoration Algorithm (MFRA) as an innovative disaster recovery strategy for Elastic Optical Networks (EONs). MFRA utilizes the maximum flow concept in an auxiliary graph and outperforms the Path Restoration Algorithm with Probability Awareness (PRPA) \cite{juliana23} in blocking rate, average service interruptions, and restoration efficiency.

The section on Graphs and Dynamic Flows in EONs traces the research evolution, highlighting the significance of Time-Varying Graphs (TVG) in accurately representing network component relationships. Dynamic maximum flow and minimum cost algorithms are crucial theoretical foundations for the proposed strategies.

Performance Evaluation, conducted through simulations on a realistic USA topology considering disasters and cascade failures, reveals MFRA's superiority over PRPA in blocking rate, average interruptions, and restoration efficiency. Complexity analysis provides insights into the computational demands of MFRA.

In conclusion, the Maximum Flow-based Restoration Algorithm proves to be a promising strategy for efficiently recovering services in disaster-affected EONs, contributing significantly to optical communications research. Future studies could expand to include additional cascade events and analyze the monetary consequences of disasters, further enhancing this innovative approach.

\input{acronyms}

\bibliographystyle{IEEEtran}
\bibliography{IEEEabrv,biblio.bib}

\end{document}

%% file: acronyms.tex
\acrodef{EON}{elastic optical network}
\acrodef{TVG}{Grafo Variante no Tempo}
\acrodef{QoS}{Qualidade de Serviço}
\acrodef{FIFO}{algoritmo First-In, First-Out}
\acrodef{PRPA}{algoritmo de Restauração de Caminho com Consciência da Probabilidade de Falha}
\acrodef{MFRA}{Algoritmo de Restauração por Fluxo Máximo}